%% file: main.tex
\def\twocol{}
\ifdefined\twocol
  \documentclass[final,5p,times,twocolumn]{elsarticle}
\else
  \documentclass[preprint,12pt]{elsarticle}
\fi
\usepackage{amsmath,amssymb,amsthm}
\usepackage[colorlinks=true,linkcolor=blue,citecolor=blue,urlcolor=blue]{hyperref}
\usepackage{algorithm}
\usepackage{algpseudocode}
\usepackage{tikz}
\biboptions{numbers,sort&compress}

\newtheorem{theorem}{Theorem}
\newtheorem{proposition}[theorem]{Proposition}
\newtheorem{lemma}[theorem]{Lemma}
\newtheorem{corollary}[theorem]{Corollary}
\newtheorem{definition}{Definition}

\journal{Operations Research Letters}

\begin{document}
\begin{frontmatter}

\title{Optimal Sequential Edge Testing for Ancestor Identification in Uncertain Directed Acyclic Graphs}

% TODO (author): complete the postal addresses (department, street, postcode) of both affiliations.
\author[a]{Jaejin Lee\corref{cor1}}
\ead{jaejin.lee@intel.com}
\author[b]{Kabsoo Jang}
\author[b]{George Runger}

\cortext[cor1]{Corresponding author.}

\affiliation[a]{organization={Intel Corporation},      % <-- here
                city={Chandler},
                state={AZ},
                country={USA}}

\affiliation[b]{organization={School of Computing and Augmented
                Intelligence, Arizona State University},
                city={Tempe},
                state={AZ},
                country={USA}}

\begin{abstract}
We study sequential testing on a directed acyclic graph
with uncertain edges and a known prior.
Edges can be tested at a cost to identify all vertices
that reach a target vertex at minimum expected cost.
When edge outcomes are independent across blocks and
the block graph is acyclic, solving the blocks separately
is optimal.
When all uncertain edges are independent, an optimal
policy runs in polynomial time, although computing its
expected cost is \#P-hard.
\end{abstract}


\end{frontmatter}

\input{intro_v2}
\input{model}
\input{block_alg}
\input{optimal}
\input{conclusion}

% TODO (author): confirm each of the three statements below before submission.

\section*{CRediT authorship contribution statement}
\textbf{Jaejin Lee:} Conceptualization, Methodology,
Formal analysis, Validation, Writing.
\textbf{Kabsoo Jang:} Conceptualization, Software, Validation.
\textbf{George Runger:} Conceptualization,
Supervision.

\section*{Funding}
This research did not receive any specific grant from funding agencies in the public, commercial, or not-for-profit sectors.

\section*{Data availability}
The code used for the numerical verification is available from the corresponding author upon request.

\section*{Declaration of generative AI and AI-assisted technologies in the manuscript preparation process}
During the preparation of this work, the authors used an AI tool (MS Copilot)
to improve grammar and clarity. After using this tool, the authors
reviewed and edited the content as needed and take full
responsibility for the content of the published article.

\section*{Notices \& Disclaimers}
This work was conducted independently and does not use any
Intel proprietary data, confidential information, or internal
systems. The views expressed are those of the authors and
do not necessarily represent the views of Intel Corporation

\bibliography{refs}
\end{document}

%% file: intro_v2.tex
\section{Introduction}

Sequential testing concerns the adaptive selection of
costly tests to determine properties of a system under
uncertainty~\cite{unluyurt2004}.
We study a particular problem on a directed acyclic
graph (DAG), where some edges are known to exist,
while the status of the remaining edges is uncertain,
with a known prior distribution that allows for
dependence among uncertain edges.
Each uncertain edge can be tested at a known cost
to determine whether it is present.
Our objective is to identify all vertices that can
reach a given target vertex, called its ancestors,
at minimum expected testing cost.

One motivation comes from causal Bayesian
networks~\cite{pearl2009,heckerman2008tutorial}.
When the possible directions of causal relationships
are known, their existence may remain uncertain after
learning the network structure from data~\cite{friedman2003}.
Resolving these uncertainties may require costly
experiments or expert
assessments~\cite{agrawal2019abcd,dasilva2026expert}.
This motivates the need for an efficient testing
strategy that exploits the available information
rather than testing every uncertain relationship
in the network.

A closely related problem is source--destination
connectivity determination in uncertain directed
graphs~\cite{fu2017connectivity}, where the goal is
to decide whether one given vertex reaches another.
For this problem, selecting the optimal first edge
to test is NP-hard even under independent edge outcomes.
In contrast, our problem requires determining the
reachability of every vertex to the target.
Since the status of every vertex must be resolved,
a policy has no choice about which part of the graph
to explore.
We show that this requirement permits a decomposition
of the testing problem and leads to a polynomial-time
optimal policy under independence.

Our problem is also a special case of equivalence class
determination (ECD), studied by~\citet{golovin2010}
in Bayesian active learning and independently as group
identification by~\citet{bellala2012group}.
In ECD, hypotheses are partitioned into equivalence
classes, and tests are selected adaptively at minimum
expected cost until all remaining possible hypotheses
belong to the same equivalence class.
In our problem, each hypothesis corresponds to a
possible graph realization, and two graph realizations
belong to the same equivalence class if they yield
the same ancestor set for the target vertex.
ECD remains an active research topic, with extensions
to overlapping classes~\cite{javdani2014near,chen2015submodular}
and correlated, noisy tests~\cite{chen2017near}.
The greedy algorithm of~\citet{golovin2010},
Equivalence Class Edge Cutting (EC$^2$), applies to
our problem, but its direct application may require
enumerating exponentially many graph realizations.

We show that when the outcomes of uncertain edges
starting in different blocks of vertices are independent
and the block graph is acyclic, solving the local
testing problems separately in reverse topological
order is optimal, even though competing policies may
interleave tests across blocks.
When the local problems are solved exactly, the
computational work is exponential only in the largest
number of uncertain edges starting in any one block.
When they are solved approximately, the largest local
approximation factor bounds the global approximation
factor.

When all uncertain edges are independent, each vertex
forms a separate block, and the optimal policy tests
the outgoing uncertain edges of each vertex in
decreasing order of the ratio of presence probability
to testing cost.
Computing its exact expected cost, however, is
\#P-hard even with unit testing costs.

%% file: model.tex
\section{Problem definition: Minimum-cost ancestor-set determination}
\label{sec:model}

Let $G=(V,A\cup E)$ be a directed acyclic graph with a
target vertex $d\in V$, where $A$ is the set of known
edges and $E$ is the set of uncertain edges, with
$A\cap E=\emptyset$.

A graph realization $\omega\in\{0,1\}^{E}$ specifies
which uncertain edges are present and which are absent.
We assume a known probability distribution $P$ over
graph realizations, allowing dependence among uncertain
edges. Let $\Omega$ denote the set of realizations with
positive probability.

Testing an uncertain edge $e\in E$ reveals its presence
or absence without error and incurs a known positive
cost $k_e$.
For a realization $\omega\in\Omega$, let $R(\omega)$
denote the ancestor set of $d$, that is, the set of
vertices that can reach $d$ through known edges and
uncertain edges present in $\omega$, with
$d\in R(\omega)$ by convention.

An adaptive testing policy selects an untested edge
based on previously observed test outcomes, or
terminates testing.
A realization $\omega\in\Omega$ is consistent with
the observed test outcomes if it agrees with all of them.
A policy $\pi$ is feasible if, upon termination, all
consistent realizations have the same ancestor set.

Our objective is to find a feasible adaptive testing
policy that minimizes the expected total testing cost.
Let $Q_\pi(\omega)$ denote the set of edges tested by
policy $\pi$ under realization $\omega$. The problem is
\begin{equation}
    \min_{\pi\text{ feasible}}
    \mathbb{E}_{\omega\sim P}
    \left[
        \sum_{e\in Q_\pi(\omega)} k_e
    \right].
    \label{eq:objective}
\end{equation}
When $k_e=1$ for all $e\in E$, the objective reduces to
minimizing the expected number of tests.

%% file: block_alg.tex
\section{Block decomposition}
\label{sec:decomposition}

We first consider the general case in which uncertain
edges may be dependent.
We show that when dependence is confined to groups
of vertices and these groups admit an acyclic ordering,
an optimal policy can be obtained by solving smaller
testing problems separately.

Without loss of generality, assume that no uncertain
edge starts at $d$. Since $G$ is acyclic, any such edge
can be moved to start at a new vertex with no other
incident edge, preserving its outcome, testing cost,
and dependence on other edges.
The new vertex never reaches $d$.
We construct the blocks after this transformation.

Partition $V\setminus\{d\}$ into blocks
$B_1,\ldots,B_m$. Let $E_i$ denote the set of uncertain
edges starting in $B_i$, and let $\omega_i$ denote
their outcomes. We assume that:

\begin{enumerate}
    \item[(i)] The outcome vectors
    $\omega_1,\ldots,\omega_m$ are mutually independent.
    \item[(ii)] Every edge starting in $B_i$ ends at $d$,
    within $B_i$, or in a block $B_j$ with $j<i$.
\end{enumerate}

Condition (i) allows dependence among uncertain edges
within each block, while condition (ii) requires
the edges between blocks to follow a reverse
topological ordering.

Given a partition of the uncertain edges into mutually
independent groups, the blocks can be constructed
as follows.
Place the starting vertices of the edges in each group
in the same block, merge blocks that share a vertex,
and let every remaining non-target vertex form its
own block.
The block graph has one node for each block and an arc
from one block to another whenever an edge in
$A\cup E$ goes from the former to the latter.
If the block graph contains directed cycles, we merge
each of its strongly connected components into
a single block.
Numbering the resulting blocks in reverse topological
order satisfies both conditions.

A single block containing all non-target vertices
always satisfies both conditions. When all uncertain
edges are independent, each vertex can form a
separate block.

\subsection{Optimality of block decomposition}

For a realization $\omega\in\Omega$, define
\[
    S_i(\omega)=\{d\}\cup
    \left(R(\omega)\cap\bigcup_{j<i}B_j\right).
\]
Thus, $S_i(\omega)$ consists of the target vertex
and its ancestors in the preceding blocks.
When the blocks are processed in the order
$B_1,\ldots,B_m$, the set $S_i(\omega)$ is known
before $B_i$ is processed and plays the role of
the target for $B_i$.

\begin{definition}[Local problem]
\label{def:local}
Fix a block $B_i$ and a set $S$ that is a possible
value of $S_i(\omega)$, called an attainable set
for $B_i$.
The local problem for $B_i$ given $S$ is to identify
all vertices in $B_i$ that can reach a vertex in $S$
through a path whose other vertices lie in $B_i$.
Only edges in $E_i$ may be tested, and their outcomes
follow the marginal distribution of $\omega_i$.
A local realization is an outcome of $\omega_i$ with
positive probability.
A local policy is feasible if, upon termination, all
local realizations consistent with the observed
outcomes give the same set of such vertices.
Let $L_i(S)$ denote the minimum expected testing cost
over feasible local policies.
\end{definition}

\begin{lemma}
\label{lem:block}
Under condition (ii), the following hold for every
block $B_i$ and every realization $\omega\in\Omega$.
\begin{enumerate}
    \item[(a)] $S_i(\omega)$ does not depend on the
    outcomes of the edges in $E_i$.
    \item[(b)] A vertex in $B_i$ is an ancestor of $d$
    if and only if it reaches a vertex in $S_i(\omega)$
    through a path whose other vertices lie in $B_i$.
\end{enumerate}
\end{lemma}

\begin{proof}
(a) By condition (ii), an edge starting in a block ends
at $d$, in the same block, or in an earlier block.
Hence a path that starts in a block before $B_i$ stays
in blocks before $B_i$ until it reaches $d$, and
therefore uses no edge of $E_i$.

(b) Suppose a vertex $u\in B_i$ reaches $d$, and
consider a path from $u$ to $d$.
Let $v$ be the first vertex on this path outside $B_i$.
By condition (ii), $v$ is either $d$ or a vertex in
an earlier block.
Since the path continues from $v$ to $d$, $v$ is
an ancestor of $d$, and thus $v\in S_i(\omega)$.
Conversely, every vertex in $S_i(\omega)$ reaches $d$,
so any vertex that reaches a vertex in $S_i(\omega)$
also reaches $d$.
\end{proof}

The block policy processes the blocks in the order
$B_1,\ldots,B_m$. When processing $B_i$, it uses
the ancestor sets identified in the preceding blocks
to construct $S_i(\omega)$ and solves the corresponding
local problem optimally.

\begin{theorem}
\label{thm:decomposition}
Under conditions (i) and (ii), the block policy is
feasible and optimal, and the minimum expected
testing cost is
\begin{equation}
    \mathbb{E}_{\omega\sim P}
    \left[
        \sum_{i=1}^{m}L_i(S_i(\omega))
    \right].
    \label{eq:block_cost}
\end{equation}
\end{theorem}

\begin{proof}
Consider any feasible deterministic policy $\pi$.
Let $K_i$ denote its testing cost incurred on edges
in $E_i$. Fix a realization $y$ of all uncertain
edges outside $E_i$ with positive probability.
By Lemma~\ref{lem:block}, this fixes $S_i(\omega)$,
and by condition (i), the conditional distribution
of $\omega_i$ remains unchanged.

Construct a local policy that follows $\pi$ but
obtains the outcomes of tests outside $E_i$ from
$y$ without incurring their costs.
This policy is feasible for the local problem.
Otherwise, two local realizations consistent with
the observed outcomes could yield different ancestor
sets within $B_i$. By independence, both could be
combined with $y$ to form consistent global
realizations, contradicting the feasibility of $\pi$.

Consequently,
\[
    \mathbb{E}[K_i\mid y]
    \geq L_i(S_i(\omega)).
\]
Taking expectations and summing over the blocks gives
\[
    \mathbb{E}\left[\sum_{i=1}^{m}K_i\right]
    \geq
    \mathbb{E}\left[
        \sum_{i=1}^{m}L_i(S_i(\omega))
    \right].
\]
The same lower bound holds for randomized policies,
which are mixtures of deterministic policies.

We now show that the block policy attains this bound.
Initially, $S_1(\omega)=\{d\}$.
Once the ancestors in the preceding blocks have been
identified, $S_i(\omega)$ is known.
By Lemma~\ref{lem:block}, solving the local problem
identifies precisely the ancestors in $B_i$.
By induction, the block policy identifies the entire
ancestor set after processing all blocks and is
therefore feasible.

By condition (i), the conditional expected testing
cost at each block is $L_i(S_i(\omega))$.
Taking expectations and summing over the blocks
establishes optimality.
\end{proof}

\begin{figure}[t]
\centering
\begin{tikzpicture}[
    >=stealth,
    v/.style={circle,draw,minimum size=6mm,inner sep=0pt},
    l/.style={font=\footnotesize}
]
\node[v] (3) at (0,0) {$3$};
\node[v] (1) at (1.7,0) {$1$};
\node[v] (2) at (3.1,1) {$2$};
\node[v,double] (d) at (4.5,0) {$d$};

\draw[->,dashed] (3) -- node[below] {$f$} (1);
\draw[->,dashed] (1) -- node[above left] {$c$} (2);
\draw[->,dashed] (2) -- node[above right] {$a$} (d);
\draw[->,dashed] (1) -- node[below] {$b$} (d);

\draw[dotted,rounded corners=4pt] (1.2,-0.5)
    rectangle (3.6,1.5);
\draw[dotted,rounded corners=4pt] (-0.45,-0.5)
    rectangle (0.45,0.5);

\node[l] at (1.7,1.2) {$B_1$};
\node[l] at (0,0.8) {$B_2$};
\end{tikzpicture}
\caption{Two blocks with dependent uncertain edges
within $B_1$ and independent outcomes across blocks.
Dashed arrows denote uncertain edges.}
\label{fig:block-example}
\end{figure}
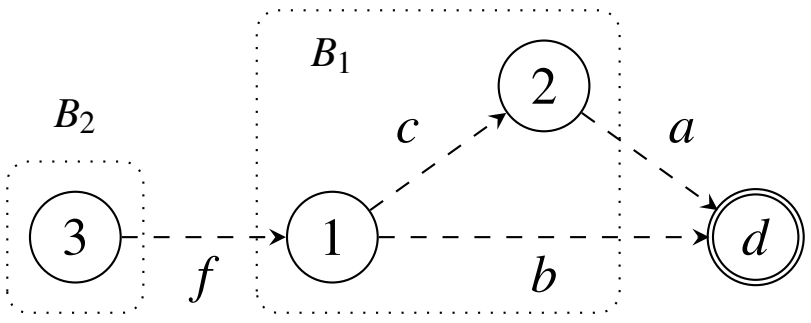

\paragraph{Example}
Consider the graph in Figure~\ref{fig:block-example},
with uncertain edges $a=(2,d)$, $b=(1,d)$,
$c=(1,2)$, and $f=(3,1)$, all with unit testing costs.
Suppose that whenever $a$ is present, both $b$ and
$c$ are absent. The five realizations of $(a,b,c)$
satisfying this condition are equally likely.
Edge $f$ is independent of the other edges and is
present with probability $1/2$.

The graph admits two blocks, $B_1=\{1,2\}$ and
$B_2=\{3\}$. For $B_1$, testing $a$ first gives
an expected cost of $1.8$, whereas testing $b$
first gives an expected cost of $1.6$.
The latter is optimal because no first test determines
the ancestor set in more than two of the five
equally likely realizations.

Vertex $1$ reaches $d$ exactly when $b$ is present.
Thus, edge $f$ is tested only when $b$ is present,
which occurs with probability $2/5$.
The optimal expected cost is therefore
$1.6+2/5=2$, by Theorem~\ref{thm:decomposition}.

\subsection{Computational complexity and approximation}

Each local problem is itself an ECD problem, where
two local realizations belong to the same equivalence
class if they give the same ancestor set within
the block.

When the distribution of each $\omega_i$ is given
explicitly, the local problem can be solved by dynamic
programming with at most $3^{|E_i|}$ states.
The block policy therefore considers at most
\[
    \sum_{i=1}^{m}3^{|E_i|}
\]
local states during execution, rather than
$3^{|E|}$ states for the entire graph.
The computational work is thus exponential only
in the largest number of uncertain edges starting
in any one block.

The local problems need not be solved optimally.
The following result establishes a global
approximation guarantee based on the approximation
guarantees of the individual blocks.

\begin{corollary}
\label{cor:block_approx}
Under conditions (i) and (ii), suppose that for each
block $B_i$ and every attainable set $S$, the local
problem is solved by a feasible policy with expected
cost at most $\alpha_i L_i(S)$, where $\alpha_i\geq 1$.
Then the approximation factor of the block policy
is at most
\[
    \max_{1\leq i\leq m}\alpha_i.
\]
\end{corollary}

\begin{proof}
The feasibility argument in
Theorem~\ref{thm:decomposition} remains valid when
the local policies are approximate.
The expected total testing cost is bounded by
\[
    \mathbb{E}\left[
        \sum_{i=1}^{m}\alpha_i L_i(S_i(\omega))
    \right]
    \leq
    \left(\max_{1\leq i\leq m}\alpha_i\right)
    \mathbb{E}\left[
        \sum_{i=1}^{m}L_i(S_i(\omega))
    \right].
\]
The result follows from
Theorem~\ref{thm:decomposition}.
\end{proof}

As an application, consider the EC$^2$ algorithm
of~\citet{golovin2010}.
Let $q_i$ be the smallest positive probability
of a local realization in $B_i$.
Since the total weight of pairs of realizations in
different equivalence classes is at most one and each
such pair has weight at least $q_i^2$, the approximation
bound of \citet{al2026minimum} gives a factor of at most
$4(1+2\ln(1/q_i))$.

Suppose EC$^2$ is applied to a nonempty subset $I$
of blocks and the remaining blocks are solved
optimally.
By Corollary~\ref{cor:block_approx}, the approximation
factor is at most
\begin{equation}
    4\left(1+2\max_{i\in I}\ln\frac{1}{q_i}\right).
    \label{eq:block_approx}
\end{equation}
Applying the same bound to EC$^2$ on the entire
graph gives
\[
    4\left(1+2\ln\frac{1}{p_{\min}}\right)
    =
    4\left(1+2\sum_{i=1}^{m}\ln\frac{1}{q_i}\right),
\]
where $p_{\min}$ is the smallest positive probability
of a graph realization and the equality follows
from condition (i).

Block decomposition therefore replaces the sum
of logarithmic terms by their maximum over the
blocks solved by EC$^2$.
In the single-block case, both approaches are
equivalent.
This comparison concerns approximation guarantees,
not actual expected testing costs on individual
instances.

In general, the local problem is NP-hard.
To see this, consider an instance of the optimal
binary decision tree problem~\cite{hyafil1976},
where each object is represented by a distinct
binary vector of test outcomes.
Construct a graph with one non-target vertex for
each test and one uncertain edge from each vertex
to $d$. Each object corresponds to a graph
realization, and the prior is uniform over these
realizations.
With unit testing costs, identifying the ancestor
set is equivalent to identifying the object.
Thus, the optimal binary decision tree problem
reduces to our problem with a single block.

%% file: optimal.tex
\section{Blocks with independent uncertain edges}
\label{sec:independent}

The local problem is an ECD problem and is NP-hard
in general, as shown in Section~\ref{sec:decomposition}.
We now identify a special case that can be solved
optimally in polynomial time.
We call a block $B_i$ independent if it consists of
a single vertex $u_i$ and the uncertain edges in $E_i$
are mutually independent, with presence probabilities
$p_e\in(0,1)$ for all $e\in E_i$.

\subsection{Optimal local policy}

Consider an independent block $B_i=\{u_i\}$ and
an attainable set $S$.
If a known edge $(u_i,v)\in A$ has $v\in S$, then
$u_i$ reaches $d$ without further testing.
Otherwise, by Lemma~\ref{lem:block}, $u_i$ reaches $d$
if and only if at least one edge in
\[
    E_i(S)=\{(u_i,v)\in E_i:v\in S\}
\]
is present.
The other edges in $E_i$ end at vertices that do not
reach $d$, and by independence, testing them provides
no information about the edges in $E_i(S)$.
The local problem is therefore to determine whether
at least one edge in $E_i(S)$ is present, and its
solution is the classical probability-to-cost ordering
rule~\cite{unluyurt2004}.

\begin{lemma}
\label{lem:ratio-order}
Let $B_i=\{u_i\}$ be an independent block and let $S$
be an attainable set for $B_i$.
If a known edge connects $u_i$ to a vertex in $S$,
then $L_i(S)=0$.
Otherwise, let $e_1,\ldots,e_r$ be the edges in
$E_i(S)$, ordered such that
\[
    \frac{p_{e_1}}{k_{e_1}}\geq\cdots\geq
    \frac{p_{e_r}}{k_{e_r}}.
\]
Testing the edges in this order until one is found
present or all are found absent is optimal, and
\begin{equation}
    L_i(S)=\sum_{j=1}^{r}k_{e_j}
    \prod_{\ell<j}(1-p_{e_\ell}).
    \label{eq:local-cost}
\end{equation}
\end{lemma}

\begin{proof}
The first case is immediate. In the second case,
since $p_e\in(0,1)$ for every edge, a feasible policy
cannot terminate before one edge in $E_i(S)$ is found
present or all are found absent.
Before the first positive outcome, all observed
outcomes are negative, so a deterministic policy
follows a fixed testing order.
Consider two adjacent edges $a$ and $b$.
The difference in expected cost between testing
$a$ before $b$ and testing $b$ before $a$,
conditional on reaching these two tests, is
\[
    k_a+(1-p_a)k_b
    -k_b-(1-p_b)k_a
    =k_ap_b-k_bp_a.
\]
Hence testing $a$ before $b$ does not increase the
expected cost whenever $p_a/k_a\geq p_b/k_b$.
Repeated exchanges establish the optimal ordering.
Randomization cannot improve the minimum.
Equation~\eqref{eq:local-cost} follows because
edge $e_j$ is tested only when all preceding
edges are absent.
\end{proof}

\subsection{The backward policy}

We now give an optimal policy for the entire graph
when all uncertain edges are mutually independent,
with $p_e\in(0,1)$ for all $e\in E$.
Number the non-target vertices $u_1,\ldots,u_m$ in
reverse topological order and let $B_i=\{u_i\}$.
These blocks satisfy conditions (i) and (ii), and
every block is independent.
The backward policy starts with $S_1(\omega)=\{d\}$
and processes $u_1,\ldots,u_m$ in this order.
At $u_i$, with $S=S_i(\omega)$, it identifies $u_i$ as
an ancestor without testing if a known edge connects
$u_i$ to a vertex in $S$.
Otherwise, it tests the edges in $E_i(S)$ in decreasing
order of $p_e/k_e$ until one is found present or all
are found absent.
If $u_i$ is identified as an ancestor, then
$S_{i+1}(\omega)=S_i(\omega)\cup\{u_i\}$; otherwise,
$S_{i+1}(\omega)=S_i(\omega)$.

\begin{theorem}
\label{thm:backward-optimal}
When all uncertain edges are independent, the backward
policy is feasible and optimal.
It can be implemented in
\[
    O\bigl(|V|+|A|+|E|\log(1+|E|)\bigr)
\]
time, excluding the time required to conduct tests.
\end{theorem}

\begin{proof}
The backward policy is the block policy for the
blocks $B_i=\{u_i\}$, and by
Lemma~\ref{lem:ratio-order}, it solves every local
problem optimally.
Its feasibility and optimality therefore follow from
Theorem~\ref{thm:decomposition}.

Topological sorting and sorting the outgoing
uncertain edges by $p_e/k_e$ require
$O(|V|+|A|+|E|\log(1+|E|))$ time in total.
After preprocessing, each vertex and edge is
examined at most once.
\end{proof}

Lemma~\ref{lem:ratio-order} applies to each block
separately, which gives three cases.
If every block is independent, the entire problem
is solved in polynomial time by
Theorem~\ref{thm:backward-optimal}.
If only some blocks are independent, the block policy
solves these blocks by Lemma~\ref{lem:ratio-order} and
the remaining blocks exactly or approximately.
When EC$^2$ is used for the remaining blocks,
Corollary~\ref{cor:block_approx} guarantees a global
approximation bound no worse than the corresponding
bound for applying EC$^2$ to the entire graph.
If no block is independent, the results of
Section~\ref{sec:decomposition} apply unchanged.

The polynomial-time result relies on the requirement
to identify all ancestors.
Unlike source--destination connectivity
determination~\cite{fu2017connectivity}, where
the status of intermediate vertices need not be
resolved, our problem requires the reachability
of every vertex to be determined.
This requirement enables optimal local testing
decisions to form a globally optimal policy.

\subsection{Computing the optimal expected cost}

Although the optimal policy can be implemented
in polynomial time when all uncertain edges are
independent, computing its exact expected testing
cost is computationally hard.

\begin{proposition}
\label{prop:hardness}
Computing the optimal expected testing cost exactly
is \#P-hard under polynomial-time Turing reductions,
even when all uncertain edges are independent and
all testing costs are equal to one.
\end{proposition}

\begin{proof}
Consider the two-terminal reliability problem on a
directed acyclic graph $G$ with source $s$ and target
$d$, where uncertain edges are independently present.
Computing the probability that $s$ reaches $d$
is \#P-hard~\cite{provan1986}.

Assign unit testing costs to all uncertain edges
and let $J^*(G)$ denote the minimum expected testing
cost for identifying the ancestor set of $d$.
Construct a graph $G'$ by adding a new vertex $z$
and a single uncertain edge $(z,s)$ with presence
probability $1/2$ and unit testing cost.
The new edge is independent of all other edges.

The addition of $z$ does not change the ancestor
status or the testing decisions of the original
vertices under the backward policy.
The new edge is tested if and only if $s$ reaches $d$.
By Theorem~\ref{thm:backward-optimal},
\[
    J^*(G')=J^*(G)+\Pr(s\text{ reaches }d).
\]
Thus,
\[
    \Pr(s\text{ reaches }d)=J^*(G')-J^*(G).
\]
An algorithm computing the optimal expected testing
cost exactly would therefore solve the two-terminal
reliability problem with two calls.
\end{proof}

The expected testing cost can nevertheless be
estimated without bias by simulating the backward
policy on sampled realizations.

%% file: conclusion.tex
\section{Concluding remarks}
\label{sec:conclusion}

We establish an optimal decomposition for a class
of sequential testing problems on directed acyclic
graphs, formulated as equivalence class determination.
When uncertain edge outcomes are independent across
blocks and the block graph is acyclic, the local
testing problems can be solved separately without
sacrificing global optimality.
Local approximation guarantees also extend to the
entire graph without accumulating across blocks.

For independent uncertain edges, the decomposition
yields a polynomial-time optimal testing policy,
although computing its exact expected cost is \#P-hard.
This result contrasts with source--destination
connectivity determination~\cite{fu2017connectivity},
for which selecting the optimal first test is NP-hard
even with independent edge outcomes.
The requirement to identify the entire ancestor
set enables the decomposition that makes our
problem tractable.

On 8,500 randomly generated small instances, the
expected costs of the proposed policies agreed with
exact dynamic programming in every instance.

The approach also applies to identifying all
vertices that reach at least one of several targets
by introducing a common target with known incoming
edges from the original targets.
The computational advantage of the decomposition
diminishes as dependence across vertices increases.
Further research includes developing efficient
testing policies within dependent blocks, relaxing
the acyclicity assumption, and considering imperfect
tests.